\documentclass{article}
\usepackage{spconf,amsmath,amssymb,graphicx}
\usepackage{enumitem}
\setlist{nosep, leftmargin=14pt}
\usepackage[table]{xcolor}

\newcommand{\chg}[1]{#1}

\title{From Scratch: Implicit Neural Representations vs State-of-the-Art Methods for MP2RAGE Reconstruction}
\name{\begin{tabular}[t]{@{}c@{}}Natascha Niessen$^{1,2}$, Brian Burns$^{3}$, Ana Beatriz Solana$^{2,4}$, Carolin M. Pirkl$^{2}$,\\ Jeffrey McGovern$^{5}$, Marion I. Menzel$^{2,6,7}$, Julia A. Schnabel$^{1,8,9,10}$, on behalf of the PREDICTOM consortium\end{tabular}}
\address{$^{1}$ School of Computation and Information Technology, Technical University of Munich, Germany\\
$^{2}$ GE HealthCare, Munich, Germany\\
$^{3}$ GE HealthCare, Seattle, WA, USA\\
$^{4}$ Department of Neuroimaging, King's College London, UK\\
$^{5}$ GE HealthCare, Waukesha, WI, USA\\
$^{6}$ Technische Hochschule Ingolstadt, Ingolstadt, Germany\\
$^{7}$ School of Natural Sciences, Technical University of Munich, Garching, Germany\\
$^{8}$ Institute of Machine Learning in Biomedical Imaging, Helmholtz Munich, Neuherberg, Germany\\
$^{9}$ School of Biomedical Engineering and Imaging Sciences, King's College London, UK\\
$^{10}$ Munich Center for Machine Learning, Germany}

\begin{document}
\maketitle
\begin{abstract}
Unlike unrolled networks, implicit neural representations (INRs) do not require training data and are invariant to sampling pattern and trajectory, enabling flexible sequence development without the need for large amounts of training data as in \chg{the} case of supervised DL-based reconstructions. Conventional methods reconstruct each MP2RAGE volume separately\chg{ and} supervised unrolled networks need large training datasets. Self-supervised INRs need no training data and allow for joint reconstruction along the contrast dimension to exploit spatial redundancies.
We compare INR reconstruction to parallel imaging reconstruction on uniformly sampled data (acquired at 1.5T and 3T) and unrolled networks on variable density sampled data (acquired at 3T and 7T).
\chg{Without the need for training data or tuning of hyperparameters, our} complex INR yields \chg{similar} image quality \chg{to} the state-of-the art reconstruction methods, while preserving the relative phase between the MP2RAGE volumes\chg{, which is crucial for contrast preservation}.
\end{abstract}

\begin{figure*}[t!]
\centering
\includegraphics[width=\linewidth]{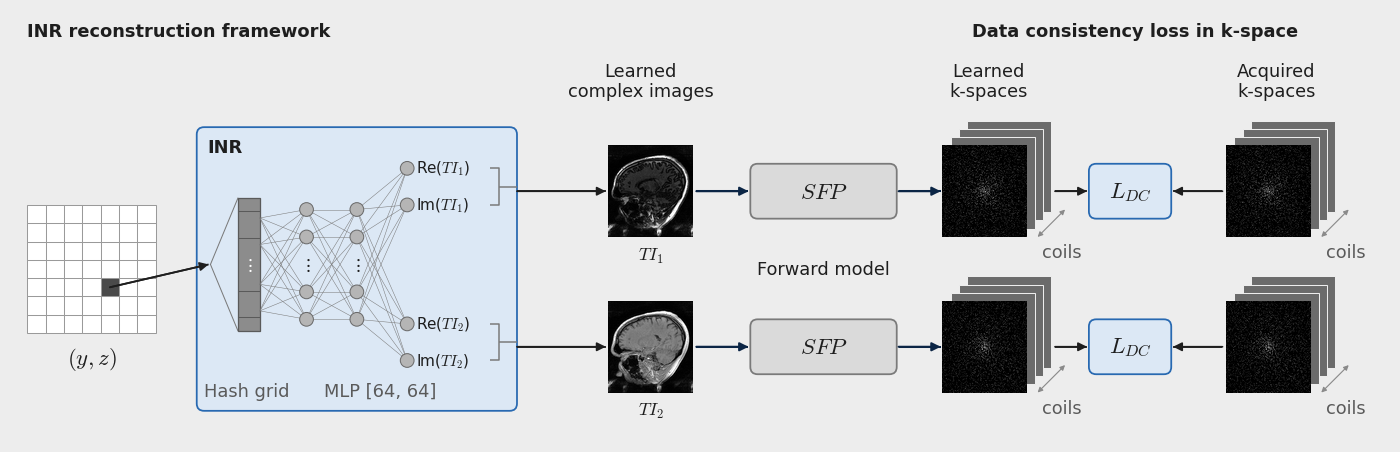}
\caption{INR reconstruction framework. A hash grid and MLP map $(y,z)$ to the real and imaginary parts of one complex image per TI. The forward model applies the coil sensitivities (S), a Fourier transform (F) and the undersampling pattern (P). The learned k-space is compared with the acquired k-space by the data consistency loss $L_{DC}$.}
\label{fig:method}
\end{figure*}

\section{Introduction}
\label{sec:intro}
MP2RAGE \cite{marques2010} is used in the clinic and research because of its ability to generate nearly pure T1w contrast by acquiring two inversion recovery (IR) images that differ by inversion time (TI).
When these images are combined in complex space to form the UNI image, the relative phase between the volumes has a large influence on contrast and must be preserved. Traditional parallel imaging and newer supervised, deep learning-based reconstructions can preserve this phase, but reconstruct each volume separately so they can not take advantage of mutual information between volumes to accelerate the acquisition further. In this work, we investigate a self-supervised implicit neural representation (INR) framework for fast, iterative sequence development which requires no training, is invariant to acquisition parameters, preserves image phase, and lays the groundwork for complementary sampling between the MP2RAGE volumes for a joint recon and potentially higher acceleration.

\section{Methods}
\label{sec:methods}
\textbf{Data.} An investigational MP2RAGE pulse sequence was used to acquire data on 4 healthy volunteers \cite{burns2026} at 1.5 T, 3 T and 7 T (GE HealthCare, Chicago, IL). Data were prospectively undersampled for the vendor \chg{provided} parallel imaging reconstruction (ARC \cite{beatty2007}) using uniform undersampling (4x) or for the vendor \chg{provided} unrolled network reconstruction (Sonic DL\texttrademark{} \cite{burns2026,ahn2022}) using variable density undersampling (8x). Spatial resolutions were $1\times1\times0.5$~mm$^3$, $1.0\times1.0\times1.0$~mm$^3$ isotropic and $0.8\times0.8\times0.8$~mm$^3$ isotropic at 1.5 T, 3 T and 7 T, respectively.

\noindent\textbf{INR reconstruction.} Both TI volumes are represented by one INR \cite{mildenhall2020nerf} $f_\theta:\mathbb{R}^2\to\mathbb{C}^{2}$ that maps image coordinates $(y,z)$ to the complex TI1 and TI2 images, $m_1(y,z)$ and $m_2(y,z)$ (Fig.~\ref{fig:method}). Embedding both contrasts in a single network enables a joint reconstruction, which leverages the anatomy they share \cite{niessen2025inr}. A hash grid encoding $\gamma(y,z)$ feeds a lightweight MLP decoder, $f_\theta(y,z)=\mathrm{MLP}_\theta\big(\gamma(y,z)\big)$. The loss is data consistency in k-space, where each learned slice's k-space equivalent obtained via the forward model is compared to the corresponding k-space slice $d_{t,c}$ of coil $c$ obtained via 1D iFFT along readout:
\begin{equation}
\mathcal{L}(\theta)=\sum_{t=1}^{2}\sum_{c=1}^{C}\big\|P\,\mathcal{F}\,(S_c\,m_t)-d_{t,c}\big\|_2^2,
\end{equation}
with coil sensitivities $S_c$, Fourier transform $\mathcal{F}$ and undersampling pattern $P$.

The network is trained from scratch for each subject and slice. Inherited from prior MPnRAGE work \cite{niessen2026mpnrage} without specific tuning for MP2RAGE or field \chg{strength}, the network parameters (16-level hash grid with 2 features per level; two-layer MLP with 64 units per layer; 200 training epochs) were held constant across all field strengths and sampling protocols. Gradient nonlinearity correction was applied, after receive coil intensity correction at 1.5 T and 3 T, where a calibration was available.

\section{Results \& discussion}
\label{sec:results}
\begin{figure*}[t]
\centering
\includegraphics[scale=1]{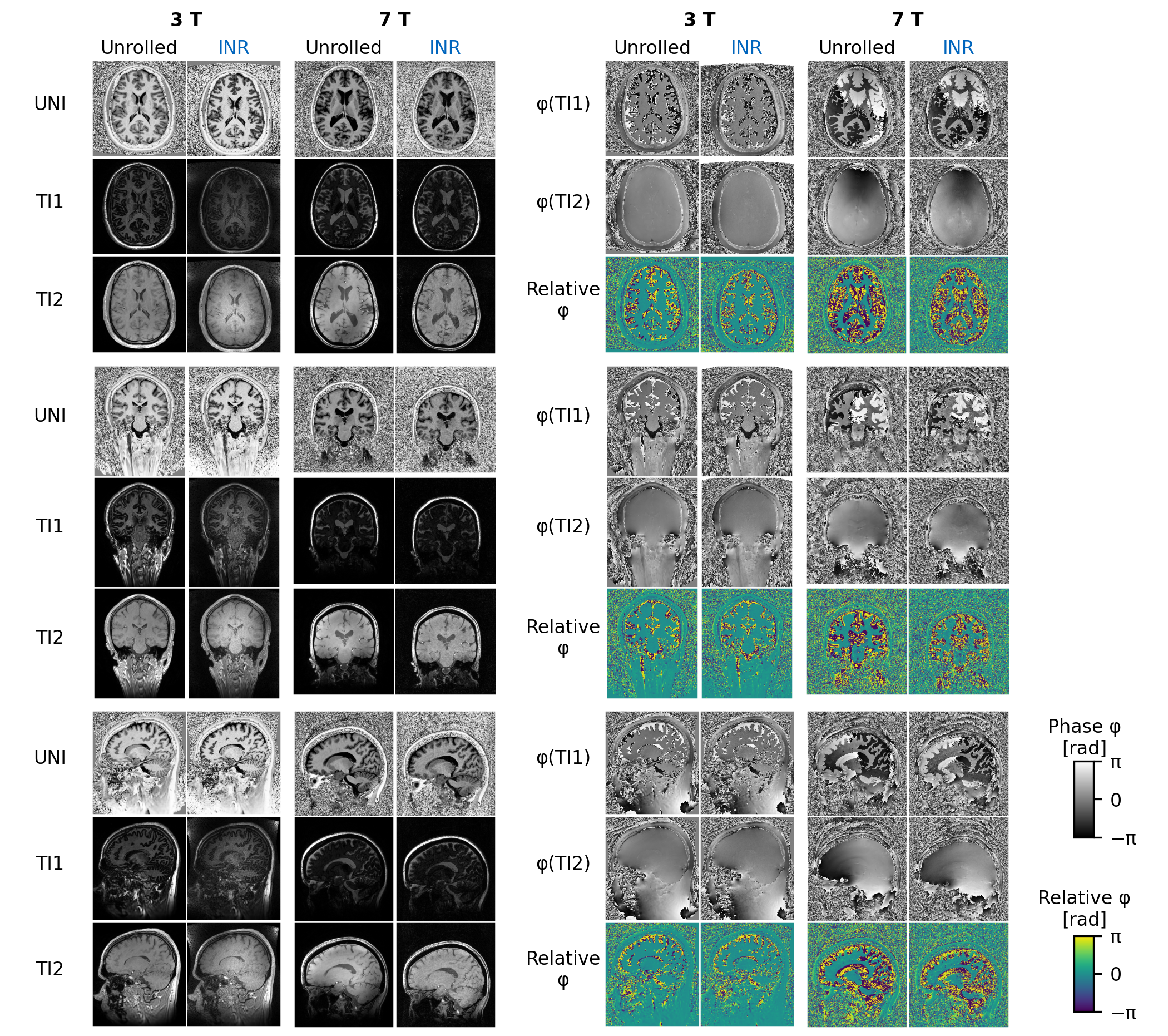}
\caption{Variable density data at 3 T and 7 T. Left: magnitude images, right: phase images. For each field strength, the unrolled reconstruction (left) and the INR reconstruction (right) of the same data are shown in axial, coronal and sagittal views: UNI, TI1, TI2, their individual and relative phase.}
\label{fig:sdl_mag}\label{fig:sdl_phase}
\end{figure*}

\begin{figure*}[t]
\centering
\includegraphics[scale=1]{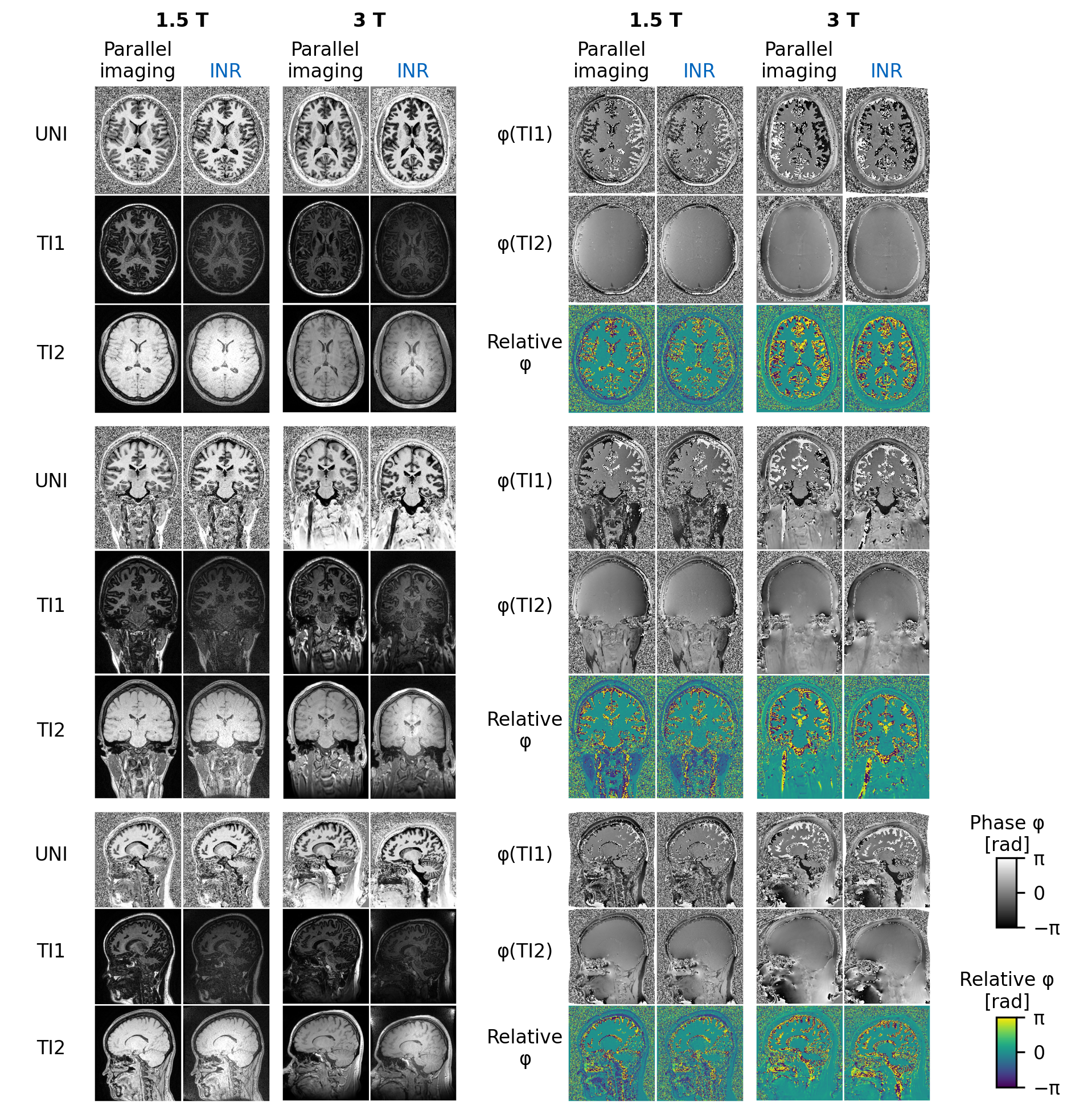}
\caption{Uniformly sampled (ARC) data at 1.5 T and 3 T, parallel imaging reconstruction (left) vs INR (right) per field strength. Layout as in Fig.~\ref{fig:sdl_mag}.}
\label{fig:arc_mag}\label{fig:arc_phase}
\end{figure*}

Fig.~\ref{fig:sdl_mag} shows axial, sagittal, and coronal views comparing the vendor's unrolled DL reconstruction versus the \chg{joint} INR reconstruction at 3 T and 7 T of variable density undersampled MP2RAGE data. Left side shows UNI image, magnitude of TI1 and TI2. Right side shows phase of TI1 and TI2 as well as their relative phase. Fig.~\ref{fig:arc_mag} shows the same views and contrasts comparing the vendor's parallel imaging reconstruction versus the INR reconstruction at 1.5 T and 3 T.

The INR reconstructs both TIs jointly, without training data or an assumed sampling pattern, with results resembling the vendor reconstructions. This suits sequence development, where new sampling patterns or parameters \chg{could} otherwise require retraining a supervised network. The comparison is qualitative, on prospectively undersampled data. For multi-contrast MPnRAGE, joint INR reconstruction outperformed PICS, subspace and locally low-rank methods, especially at higher accelerations, as shown against a fully sampled reference \cite{niessen2025inr}. The INR optimization takes about 2 s per slice (200 epochs on an NVIDIA RTX A2000), or about 10 min for 256 slices, whereas parallel imaging and Sonic DL reconstructions \chg{take under 1 minute} on the scanner. Against two separate INRs (one per TI), the joint reconstruction had the lower error on withheld k-space in 163 of 195 signal slices and explained 0.9153 of the withheld energy versus 0.9137. The joint advantage should grow with complementary undersampling of the two volumes, as in MPnRAGE \cite{niessen2025inr}, planned as future work. Residual geometric mismatch \chg{from separate recon pipelines} limits voxelwise comparison, particularly for the 3 T ARC coronal and sagittal views.
\section{Conclusion}
\label{sec:conclusion}
A self-supervised joint INR reconstruction of MP2RAGE gives image quality \chg{similar} to the vendor reconstructions and preserves the relative phase between the TI volumes, without requiring any training data. The same hyperparameters were used independent of the data, undersampling pattern\chg{,} and field \chg{strength}. Thus INR reconstructions prove to be a suitable tool, e.g., for sequence development. \chg{The joint INR framework will allow for complementary sampling between volumes and, therefore, higher acceleration in future work.}

\medskip

\noindent\textbf{Compliance with ethical standards.} In vivo data were acquired with informed consent. The IRB was reviewed under the registration Nr. 207584546 (SA-000005 and SA-000203).

\noindent\textbf{Acknowledgments.} This work is supported by the DAAD programme Konrad Zuse Schools of Excellence in Artificial Intelligence and the Munich Center for Machine Learning, both sponsored by the Federal Ministry of Research, Technology and Space. PREDICTOM is supported by the Innovative Health Initiative Joint Undertaking (IHI JU) under Grant Agreement No 101132356. The JU receives support from the European Union's Horizon Europe research and innovation programme, COCIR, EFPIA, EuropaBio, MedTechEurope and Vaccines Europe. The UK participants are supported by UKRI Grant No 10083467 (National Institute for Health and Care Excellence), Grant No 10083181 (King's College London), and Grant No 10091560 (University of Exeter). The University of Geneva is supported by the Swiss State Secretariat for Education, Research and Innovation Ref No 113152304. AI was used for specific coding tasks, figure design and review of the written text. Claude Opus 5.5 and Sonnet 5.5 (Anthropic) were used to rephrase, edit, and partly draft the text and the figure captions, and to lay out the figure panels/contents. N.N., B.B., A.B.S., C.M.P., J.M., and M.I.M. are employees of GE HealthCare.

{\footnotesize
\bibliographystyle{IEEEbib}
\bibliography{refs}}

@article{marques2010,
  author = "Marques, J. P. and Kober, T. and Krueger, G. and van der Zwaag, W. and Van de Moortele, P. F. and Gruetter, R.",
  title = "{MP2RAGE}, a self bias-field corrected sequence for improved segmentation and {T1}-mapping at high field",
  journal = "NeuroImage", volume = "49", number = "2", pages = "1271--1281", year = "2010"}

@inproceedings{niessen2025inr,
  author = "Niessen, N. and Pirkl, C. M. and Solana, A. B. and others",
  title = "{INR} meets multi-contrast {MRI} reconstruction",
  booktitle = "Reconstruction and Imaging Motion Estimation, and Graphs in Biomedical Image Analysis: First International Workshop, {RIME} 2025, and 7th International Workshop, {GRAIL} 2025",
  address = "Berlin, Heidelberg", pages = "23--33", year = "2025"}

@inproceedings{beatty2007,
  author = "Beatty, P. J. and others",
  title = "A method for autocalibrating {2-D} accelerated volumetric parallel imaging with clinically practical reconstruction times",
  booktitle = "Proc. 15th Annual Meeting ISMRM", address = "Berlin", pages = "1749", year = "2007"}

@inproceedings{burns2026,
  author = "Burns, B. and others",
  title = "Deep learning-based reconstruction of {3D} {MP2RAGE} on a high-performance head-only system at {3 T}",
  booktitle = "Proc. ISMRM Annual Meeting", year = "2026"}

@misc{ahn2022,
  author = "Ahn, S. and Wollner, U. and McKinnon, G. and Jansen, I. H. and Brada, R. and Rettmann, D. and Foo, T. K.",
  title = "Deep learning-based reconstruction of highly accelerated {3D} {MRI}",
  year = "2022", howpublished = "arXiv:2203.04674"}

@inproceedings{mildenhall2020nerf,
  author = "Mildenhall, B. and Srinivasan, P. P. and Tancik, M. and Barron, J. T. and Ramamoorthi, R. and Ng, R.",
  title = "{NeRF}: Representing scenes as neural radiance fields for view synthesis",
  booktitle = "Computer Vision -- {ECCV} 2020", pages = "405--421", year = "2020"}

@misc{niessen2026mpnrage,
  author = "Niessen, N. and Solana, A. B. and Pirkl, C. M. and others",
  title = "Highly accelerated {3D} {Cartesian} {MPnRAGE} with implicit neural representation reconstruction",
  year = "2026", howpublished = "arXiv:2609.18589"}
\end{document}